\documentclass[12pt]{article} 
\usepackage{geometry}
\usepackage{authblk}
\usepackage{amsfonts, amsmath, amsthm, amssymb, enumerate, rotate}
\usepackage{amssymb, bm, bbm, latexsym, mathrsfs}
\usepackage{graphicx}% Required for inserting images
\usepackage{color, url}
\usepackage{times}
\usepackage[english]{babel}

\usepackage{algorithm}
\usepackage{algorithmic}
\usepackage{natbib}
\usepackage[title]{appendix}
\usepackage{url}
\usepackage{epstopdf}
\usepackage{paralist} % used for: compactitem
\usepackage{float}

\begin{document}

\title{A Note on Approximate Bayesian Computation for \\
Bayesian Nonparametric Multiple Hypothesis Testing}
\author[1]{George Karabatsos}
\affil[1]{Departments of Mathematics, Statistics, and Computer Sciences\protect\\
and Educational Statistics \protect
\\ University of Illinois-Chicago \protect\\
National Institute for Theory and Mathematics in Biology (NITMB) \protect \\
Northwestern University \protect
\\
e-mail: gkarabatsos1@gmail.com, georgek@uic.edu}
\date{\today}

\maketitle
\begin{abstract}
\citet[][\textit{Biometrical Journal}]{Karabatsos25} introduced a Bayesian nonparametric approach to multiple hypothesis testing defined by a Dirichlet process prior distribution on the space of multiple testing procedures that control either the family-wise error rate or the false discovery rate among arbitrarily-dependent $p$-values. Based on this procedure, this note describes a straightforward algorithm for estimating the posterior distribution of the underlying shape function parameter, and corresponding number and indicators of significance discoveries among given observed $p$-values, using nearest-neighbor Approximate Bayesian Computation and \texttt{R} package \texttt{bnpMTP}. This straightforward algorithm is illustrated through the analysis of $p$-values reported by a famous lead exposure study.
\end{abstract}

\newpage

\section{Introduction\label{Research Strategy}}

This short note follows up on previous work that introduced a Bayesian non-parametric approach to multiple hypothesis testing, for analyzing any given set of $m$ observed $p$-values, $\{p_1,\ldots,p_m\}$.

Recall that in typical multiple hypothesis testing, $m\ge1$ null hypotheses, $\mathcal{H}=\{H_{0,1}, \ldots,H_{0,m}\}$, are tested against alternative hypotheses $\{H_{1,1},\ldots,H_{1,m}\}$, respectively, with
unknown number $m_0(P) = |\mathcal{H}_{0}(P)|\leq m$ and proportion $\pi_0=m_0/m$ of true null hypotheses (where $\mathcal{H}_{0}(P)\subseteq\mathcal{H}$), on any dataset $x$ randomly drawn from some (unknown) population distribution, $x\sim P\in\mathcal{P}$. 

When using any specific Multiple Testing Procedure (MTP), $\mathcal{R}$, to test a given set of hypotheses, $\mathcal{H}$, a traditional criterion for Type I error control is the \textit{Family-wise Error Rate (FWER)}, which is the probability ($\mathbb{P}$) of making at least one false discovery \citep{HochbergTamhane87}:
\begin{equation}\label{eq:FWER}
\mathrm{FWER}_P(\mathcal{R}) = \mathbb{P}_{X\sim P}[\text{Reject any true hypothesis, } H_{0,j}\in\mathcal{H}_{0}(P)\subseteq\mathcal{H}];
\end{equation}
and an alternative criterion is the \textit{False Discovery Rate (FDR)} \citep{BenjaminiHochberg95}, the expected ($\mathbb{E}$) proportion of false rejections out of the total number of rejected null hypotheses:
\begin{equation}
    \mathrm{FDR}_P(\mathcal{R})=\mathbb{E}_{X\sim P}[\mathrm{FDP}_P(\mathcal{R}(X))]=\mathbb{E}_{X\sim P}\left[\frac{|\mathcal{R}(X)\cap\mathcal{H}_{0}(P)|}{\mathrm{max}\{|\mathcal{R}(X)|,1\}}\right],
\end{equation}
where any specific MTP is uniquely defined by a decision function, $\mathcal{R}:x\in\mathcal{X}\mapsto\mathcal{R}(x)\subset\mathcal{H}$, which returns the subset of rejected null hypotheses. 

Multiple hypothesis testing aims to maximize the expected number of rejections while controlling the FWER or FDR at a preset level $\alpha\in(0,1)$, typically $\alpha =$ 0.05 or 0.01, etc. Any MTP $\mathcal{R}$ is said to strongly control the FWER (\textit{FDR}, resp.) if $\mathrm{FWER}_P(\mathcal{R})\leq\alpha$ (if $\mathrm{FDR}_P(\mathcal{R})\leq\pi_0\alpha\leq\alpha$, resp.) for any $\alpha\in(0,1)$ and all $P\in\mathcal{P}$ (all $\pi_0\in[0,1]$, resp.), while $\mathrm{FDR}\leq\mathrm{FWER}$, with $\mathrm{FDR}=\mathrm{FWER}$ if all null hypotheses are true, and thus $\mathrm{FWER}\leq\alpha$ implies $\mathrm{FDR}\leq\alpha$, i.e., FDR control is more liberal criterion for multiple testing \citep{TamhaneGou22}. 

Any \textit{step-up MTP} that rejects the null hypotheses with the $R_{\alpha,\nu}(x)$ smallest (valid) $p$-values:
\begin{equation}\label{eq:R.Delta}
  \textit{R}_{\alpha,\nu}(x) = \underset{r\in\{0,1,\ldots,m\}}{\mathrm{max}}\{r : p_{(r)}(x) \leq \alpha\pi(H_{0,(r)})\beta_{\nu}(r)\}.
\end{equation}
among any given $m$ ordered $p$-values, $p_{(1)}\leq\dots\leq p_{(m)}$, with $p_{(0)}\equiv0$, $p$-value \textit{weight function} $\pi:\mathcal{H}\rightarrow[0,1]$ (assume $\sum_{r=1}^m\pi(H_{0,(r)})\equiv1$), \textit{shape function} $
\beta_{\nu}(r)\equiv\int_0^{r} x \text{d}\nu(x)$ (where $\beta_{\nu}:\mathbb{R}^+\rightarrow\mathbb{R}^+$), controls the FDR under arbitrarily-dependent $p$-values, such that the MTP is uniquely defined by some probability measure $\nu$ on $(0,\infty)$ \citep{BlanchardRoquain08}.

Instead of relying on any one choice of MTP (i.e., $\nu$), which may be overly-conservative or assume an incorrect dependence structure for the given $p$-values, \citet{Karabatsos25} proposed an alternative MTP, named DP-MTP, defined by a mixture of Dirichlet process (DP) \citep[][]{Ferguson73} prior distribution that supports the entire space of MTPs, i.e. $\{\nu\}$, controlling the FDR and/or the FWER under arbitrarily-dependent $p$-values, where the DP random probability measure, $\nu\mid M\sim\text{DP}(M,\nu_0)$ is characterized by $(\nu(B_1),\ldots,\nu(B_m))\mid M\sim\mathrm{Dirichlet}_m(M\nu_0(B_1),\ldots,M\nu_0(B_m))$ (for any partition $B_1,\ldots,B_m$ of a sample space $\mathcal{X}$), with conditional expectation $\mathbb{E}[\nu(\cdot)\mid M]=\nu_0(\cdot)$, variance $\mathbb{V}[\nu(\cdot)\mid M]=\frac{\nu_0(\cdot)[1-\nu_0(\cdot)}{M+1}$, baseline measure $\nu_0$ specified by the canonical \citet{BenjaminiYekutieli01} MTP \citep[][p.971]{BlanchardRoquain08} that controls the FDR under arbitrarily-dependent $p$-values, and hyperprior distribution 
$M\sim\mathrm{Exponential}(\mu)$. Thus, DP-MTP \citep{Karabatsos25} is based entirely on the prior (predictive) distribution.

Meanwhile, Approximate Bayesian Computation (ABC) provides a range of alternative methods for approximating the posterior distribution, 
$\pi(\theta\mid\mathrm{data})\propto L(\mathrm{data}\mid \theta)$, of the parameters ($\theta$) of any given model that may be defined by a likelihood function ($L$) that is intractable, based on the ability to efficiently simulate datasets from the model's likelihood function, where the resulting approximate posterior distribution, $\pi(\theta\mid s_{\mathrm{obs}})$, is conditional on typically-insufficient summary statistics ($s_\mathrm{obs}$) of the observed data set \citep[e.g., ][]{KarabatsosLeisen18abc,Karabatsos23}. 

\citet{BiauCerouGuyader15} formally presented nearest-neighbor ABC, which for any given Bayesian model, can be used to estimate an approximate posterior distribution using a straightforward iterative sampling algorithm. Each iteration of this algorithm draws a prior predictive sample of summary statistics from the model, by drawing a sample of the model parameters from the prior distribution, then drawing a sample dataset from the model's likelihood, and then calculating the summary statistics on this sampled dataset. After running this sampling algorithm over many iterations to generate a large sample from the model's prior predictive distribution, the posterior distribution of the model parameters is estimated by the subsample corresponding to the smallest quantiles of the distances between the prior predictive samples of the summaries and the summary statistics of the original observed dataset.

Nearest neighbor ABC can be applied to estimate the posterior distribution of the aforementioned Bayesian nonparametric MTP defined by the DP prior, with a likelihood function for the $p$-values that is intractably difficult to express. This results in a novel MTP, named DP-MTP-ABC, which estimates the posterior distribution of the number $\textit{R}_{\alpha,\nu}(x)$ (eq.(\ref{eq:R.Delta})) of significant $p$-values, among $m$ total $p$-values, by drawing ($N$) DP prior predictive samples $\{\textit{R}_{\alpha,\nu^{(j)}}^{(j)}(x)\}_{j=1}^{N}$ (from draws $\nu^{(j)}\mid M^{(j)}\sim DP(M^{(j)},\nu_0)$ and $M^{(j)}\sim\mathrm{Exponential}(\mu)$ for $j=1,\ldots,N$) and then identifying the posterior as the subsample corresponding to the smallest quantiles of all the simulated (proper \citet{Brier50} score) distances, $\{d_j^{(j)}\equiv\frac{1}{m}\sum_{k=1}^m[p_{(k)}-\textbf{1}(k>\textit{R}^{(j)}_{\alpha,\nu^{(j)}}(x))]^2\}_{j=1}^N$, between the $m$ ordered $p$-values and the $m$ binary-valued (0 or 1) vector of non-significance decision indicators.

DP-MTP-ABC is illustrated through the analysis of $m=12$ $p$-values \citep[][Table 3]{NeedlemanEtAl79} from null hypothesis tests of equal group means between 58 high-lead exposed children and 100 low-lead exposed children, from ratings on 11 behavioral survey items and the total survey score, while controlling for mother's age at child's birth, number of pregnancies and educational level; father's socioeconomic status; and parental IQ. DP-MTP-ABC was applied to analyze this $p$-value dataset using level $\alpha=$ 0.05, standard weights $\pi(H_{0,(r)})=\frac{1}{m}=\frac{1}{12}$ ($r=1,\ldots,m$), and 5\% nearest neighbors of $N =$ 50,000 total $\text{DP}(M,\nu_0)$ prior samples with hyper-parameter $\mu\equiv$ 1. 

The resulting posterior distribution \{0\%,25\%,50\%,75\%,\ 100\%\} percentiles of $\textit{R}_{\alpha,\nu}(x)$ are \{5,5,5,5,6\}, of $M$ are \{0.00,0.24,0.57,1.12,9.05\}, and of the distances are \{0.43,0.51,0.51,0.51,0.51\}. 
The posterior probability of significance for each $p$-value is in Table \ref{Table.1} (from the $\textit{R}_{\alpha,\nu}(x)$ posterior). 

Remarkably, the DP-MTP-ABC analysis controls the FWER and/or FDR for arbitrarily dependent $p$-values without needing to estimate their dependence structure (e.g., inter-correlations), which manifests through the posterior distribution of the shape function $\beta(r)$ in Figure 1. The results in the last two rows of Table \ref{Table.1} suggest that, using DP-MTP  \citep{Karabatsos25}, a significant $p$-value can be identified when it attains a non-zero prior predictive probability of significance.

DP-MTP-ABC (and DP-MTP) can be run using \texttt{R} package \texttt{bnpMTP} \citep{Karabatsos25bnpMTP}, and can be easily extended to large-scale hypothesis testing \citep[as in][]{Karabatsos25} or to online testing, especially considering that predictive samples can be efficiently drawn from the DP.

\begin{table}[ht]
    \centering
    {\small
    \begin{tabular}{lcccccccccccc}
    Item  & Dis &  NPr &  Dep &  Dis  & Hyp  & Imp  & Fru  & Day  & MED  & MSD &  LoF  & Sco \\\hline
        $p$-value & 0.003   &     0.050 &    0.050 &       0.140   &    0.080 &     0.010   &   0.040    &  0.010 &  0.050   &       0.003   &     0.003   &  0.020    \\
        $\alpha$ per test & 0.004 & 0.004&  0.004& 0.004& 0.004 & 0.004& 0.004 & 0.004& 0.004& 0.004& 0.004 & 0.004\\
        PrSig.p & 0.752   &  0.000  &  0.000   &  0.000  & 0.000 & 0.245  &   0.000  &  0.245  & 0.000 &  0.752  &  0.752 &0.048\\
        PrSig.p.post & 1.000    &      0.000  &    0.000   &       0.000    &      0.000  &    1.000  &      0.000  &     1.000  &   0.000    &       1.000   &     1.000  &  0.195\\\hline
    \end{tabular}
    }
    \caption{Prior probability (PrSig.p) and posterior probability (Pr.sig.p.post) of significance (discovery) for each of twelve 2-tailed $p$-values. Test items: Dis = Distractible, NPr = Not persistent, Dep = Dependent, Dis = Disorganized; Hyp = Hyperactive,  Imp = Impulsive, Fru = Easily frustrated, Day = Daydreamer, MED = Not able to follow simple directions, MSD = Not able to follow sequence of directions, LoF = Low overall functioning, Sco = Sum score (mean) on 11 items.}
    \label{Table.1}
\end{table}

\begin{figure}[ht]
    \centering
    \includegraphics[width=10cm, height=10cm]{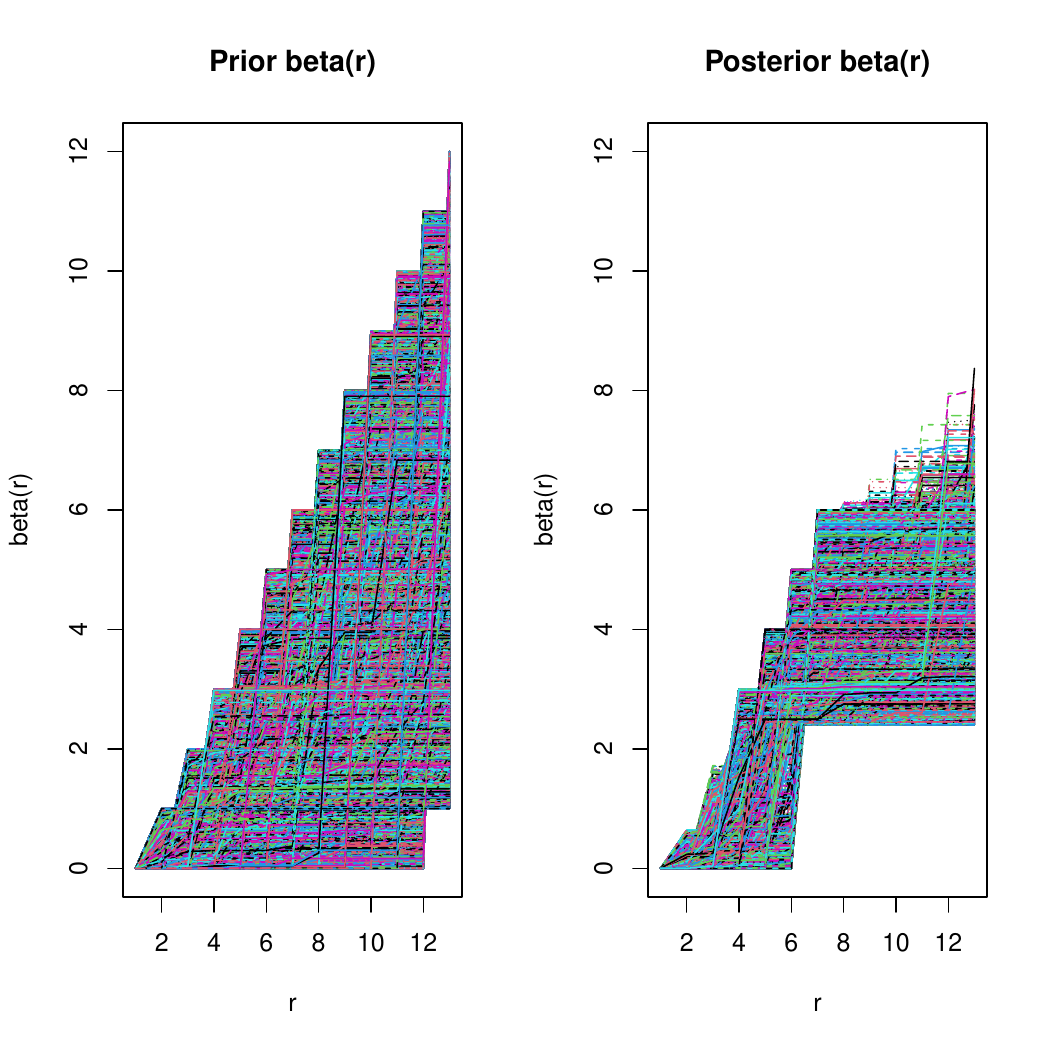}
    \caption{Prior (left) and posterior distribution (right) of the shape function, $
\beta_{\nu}(r)\equiv\int_0^{r} x \text{d}\nu(x)$.}
    \label{fig:1}
\end{figure}

\clearpage
\section*{Acknowledgments}
This research is supported in part by grants from the NSF (DMS-2235451), Simons Foundation (MPS-NITMB-00005320) to the NSF-Simons National Institute for Theory and Mathematics in Biology (NITMB), and from the National Institute for Health (1R01AA028483-01).

\bibliographystyle{apalike2}
\bibliography{Karabatsos.bib}

\end{document}